\documentclass[aps,prapplied,reprint,superscriptaddress,amsmath,amssymb]{revtex4-2}
\usepackage{graphicx}
\usepackage{bm}
\usepackage[colorlinks=true,linkcolor=black,citecolor=blue,urlcolor=black]{hyperref}
\graphicspath{{figs/}}

\begin{document}

\title{Strong photon-magnon coupling with enhanced participation ratio of spiral resonators}

\author{Tarang Singh}
\affiliation{Department of Physics, Indian Institute of Technology (Banaras Hindu University), Varanasi 221005, India}
\author{Saurabh Kushwaha}
\affiliation{Department of Physics, Indian Institute of Technology (Banaras Hindu University), Varanasi 221005, India}
\author{Rakesh Kumar Nayak}
\affiliation{Department of Physics, Indian Institute of Technology (Banaras Hindu University), Varanasi 221005, India}
\author{Biswanath Bhoi}
\affiliation{Department of Physics, Indian Institute of Technology (Banaras Hindu University), Varanasi 221005, India}
\author{Rajeev Singh}
\affiliation{Department of Physics, Indian Institute of Technology (Banaras Hindu University), Varanasi 221005, India}

\begin{abstract}
Hybrid systems with photon--magnon coupling (PMC) are promising platforms for coherent information processing. While strong PMC has been widely demonstrated, the role of the participation ratio of the resonator elements, in setting the coupling strength is yet to be fully understood in multi-element systems. We fabricate a hybrid system consisting of an elliptical spiral ring resonator (ESRR) nested inside an elliptical double split-ring resonator (EDSRR), with a YIG film loaded on the microstrip line, and vary the number of ESRR turns $N$. The experiments show an anticrossing for $N>1$, with the coupling strength and cooperativity ($C$) peaking for $N=7$ and falling at $N=9$; strong coupling (g$>\kappa,\gamma_\mathrm{m}($photon and magnon losses)) holds for $N\geq7$. The field at the YIG hardly varies with $N$ (filling factor $\eta\approx5$--6\% for all $N$ except $\eta\approx2\%$ for $N=5$), whereas the participation ratio, i.e.\ the share of rf mode field carried by the ESRR, varies non-monotonically, peaking at $N=7$ and decreasing as the ESRR approaches the EDSRR's inner ring. A coupled-mode Hamiltonian shows that $g$ tracks the participation ratio with a single fitted constant for all five devices. These results identify the participation ratio of the rf field, as a quantitative design metric for the coupling strength of multi-element planar resonators at room temperature.
\end{abstract}

\maketitle

\section{Introduction}\label{sec:intro}

Hybrid photon magnon systems have emerged as promising platforms for coherent information processing owing to the strong interaction between microwave photons and collective spin excitations\cite{kurizki2015,clerk2020,lachance2019,li2020jap,rameshti2022}. Magnons, the collective spin excitations of magnetically ordered materials are attractive building blocks for systems, where their frequency can be tuned to the magnitude of several gigahertz using static magnetic field, and further the magnons interact with microwave, optical and mechanical modes\cite{li2020jap,awschalom2021,yuan2022} where they carry the information without moving the charge\cite{yuan2022,chumak2015,barman2021}. Yttrium iron garnet (YIG) has become a widely used material in hybrid magnonic systems because of its high spin density and exceptionally low magnetic damping, making it an ideal platform for studying photon--magnon interactions \cite{chumak2015,barman2021,tabuchi2014,serga2010}.

\begin{figure*}[t]
\centering
\includegraphics[width=\textwidth]{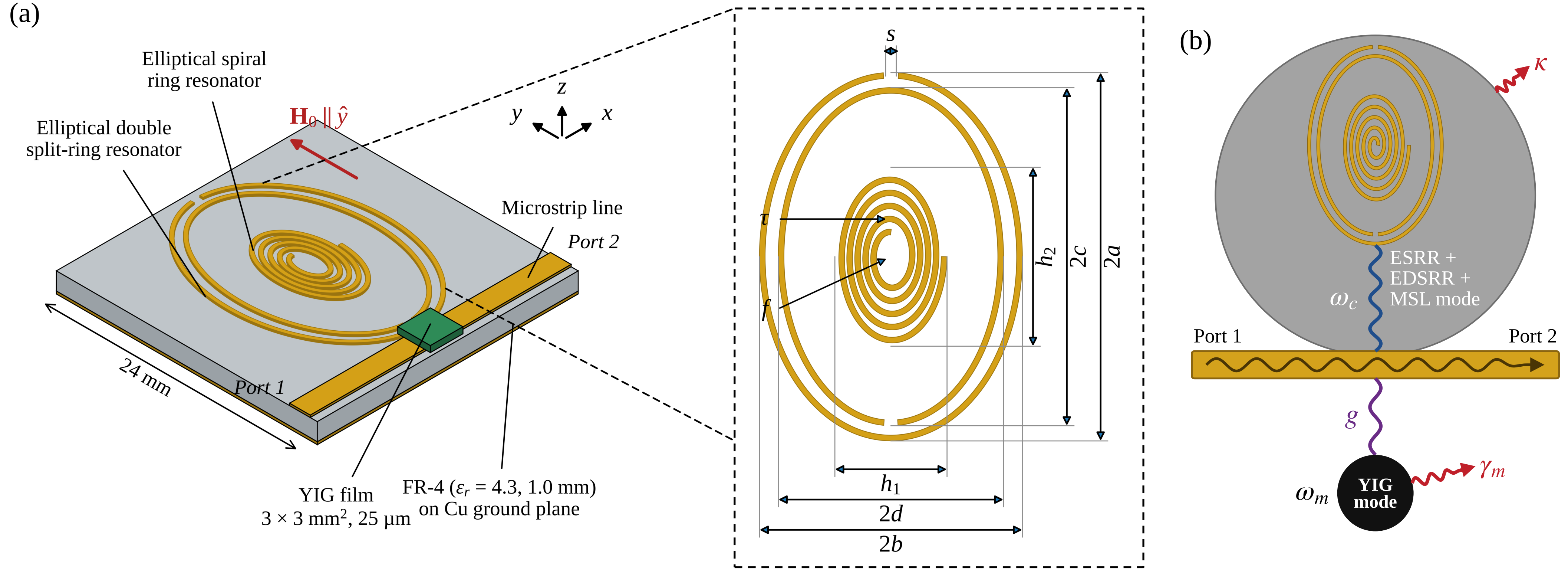}
\caption{(a) Schematic of the hybrid photon--magnon coupled system, with the geometrical dimensions defined in Tables \hyperref[tab:fixed]{I} and \hyperref[tab:spiral]{II} (b) Conceptual coupled mode figure with the collective ESRR+EDSRR+MSL mode, with frequency $\omega_c$, photon mode loss rate $\kappa$ coupled with the YIG mode ($\omega_m$) with strength g and loss $\gamma_m$ with port 1 and 2 at the end of the MSL.}
\label{fig:device}
\end{figure*}

Observed coupling of single spin to microwave photons is feeble but $N_s$ spins that precess together couple collectively and produce a coupling strength enhanced by the factor of $\sqrt{N_s}$\cite{imamoglu2009}. The enhanced result was observed with paramagnetic spin ensembles coupled to superconducting resonators\cite{kubo2010,schuster2010} and the result was predicted to be much larger for ferromagnets, where the exchange interaction locks many spins into a single macrospin\cite{soykal2010}. A YIG film of thickness in an order of millimeter consists of approximately $10^{18}$ spins\cite{tabuchi2014}, which then helps to bring the hybrid system into the strong coupling regime, where it is observed that the magnon loss rates ($\gamma_m$) and photon loss rates ($\kappa$) are substantially smaller than the coupling strength ($g$). This phenomenon was first demonstrated in a gallium doped YIG crystal and a superconducting coplanar resonator at millikelvin temperatures \cite{huebl2013} and then in using YIG spheres in three-dimensional cavities at various temperatures ranging from millikelvin\cite{tabuchi2014,goryachev2014} to room temperature\cite{zhang2014}. Further, the subsequent work reached very high cooperativities defined by $C=g^2/(\kappa\gamma_m)$\cite{goryachev2014,bourhill2016} and was successful in detecting hybrid photon magnon modes, and cavity magnon polaritons, electrically through spin pumping\cite{bai2015}. Most applications in hybrid systems are achieved by obtaining a strong coupling. At cryogenic temperature it has enabled coherent coupling between a magnon mode and a superconducting qubit\cite{tabuchi2015}, at room temperatures dark mode obtained through the magnons have been used as gradient memory\cite{zhang2015dark} and when photons and magnons also interact through a common dissipative channel, they tend to show level attraction\cite{harder2018prl,yang2019}, non reciprocal transmission\cite{wang2019}, and travelling photons in the feed line can mediate an additional indirect coupling\cite{rao2020}. Level attraction has further been observed at room temperature split ring resonator with a YIG film\cite{bhoi2019prb}. The performance improves as the coupling strength grows relative to the losses, hence making the control of $g$ a design task, especially for room temperature devices where the losses are excessive.

Planar resonators can have multiple components such as split rings, nested rings, spirals and their feed lines coupled to each other, resulting in a collective photon mode\cite{pendry1999,baena2005,bhoi2022,xiong2024}. Such collective modes are well described as hybridized combination of modes of individual elements, similar to plasmonic nanostructures\cite{prodan2003} and double split-ring resonators\cite{guo2007}. The collective mode further shares the energy among all the coupled elements, the share of particular component $i$, $p_i=U_i/U_\mathrm{total}$, where $U_i$ is the magnetic energy of the photon mode stored in element $i$ and $U_\mathrm{total}$ is the total magnetic energy, also known as the participation ratio\cite{tominaga2025}. The fraction $p_i$ is widely used in assigning the dielectric loss of superconducting resonators and qubits to particular surfaces\cite{wenner2011,wang2015}, this property further explains why spiral resonators attain a higher quality factor ($Q$) than coplanar waveguide resonators (CPW)\cite{tominaga2025}. The energy participation ratio modelling towards superconducting circuits also sets up the parameter of the circuit Hamiltonian: zero point phase fluctuations across Josephson junction follows the same scaling law (i.e fluctuation across a junction scales as the square root of junction participation)\cite{minev2021} and analogously the same principle applies to YIG coupling with the photon mode. The coupled mode model field at the sample is taken as a weighted sum of fields at every individual element of the hybrid system\cite{haus1991}, establishing that the filling factor depends on the magnitude of elements field reaching the sample and the magnitude of the mode each element carries. We also observe that the coupling of each elemental mode depends also on the magnitude of the mode that neighboring elements carry. We use the participation of the resonator elements to describe the coupling strength.

Spiral resonators are an interesting class of components to test such ideas, a spiral resonator with number of turns ($N$) resonates at a lower frequency when $N$ increases in comparison to a split-ring of the same dimensions, making the spiral resonator a compact magnetic inclusion\cite{baena2004,bilotti2007,mohan1999}. The elliptical spiral ring resonator (ESRR) couples weakly to the feedline, and it was found that planar spiral resonators coupled to the YIG film more than ten times stronger in comparison to split rings \cite{xiong2024}.

In this work we vary the number of turns ($N$) of an ESRR nested inside an elliptical double split-ring resonator (EDSRR), with N = 1, 3, 5, 7 and 9. The YIG film stays at the same position on the microstrip line (MSL) for all five devices, and the filling factor stays at $\eta \approx 5 $-$ 6 \%$. The coupling strength varies non-monotonically with $N$. We explain this behaviour using the participation ratio $p_{sp}$, the share of the mode’s rf energy carried by the spiral, that follows the same trend as $g/2\pi(N)$. A coupled-mode model, in which the spiral acts as a bridge that draws the in-phase ring configuration into the mode. Participation ratio reproduces the measured g(N) theoretically, including the peak at N = 7. This shows that an element whose own field barely reaches the YIG film can still set how strongly the film couples, and that the participation ratio can serve as a design concept for coupling in multi-element resonators.

\section{Simulation and Experimental Setup}\label{sec:setup}

\hyperref[fig:device]{Figure 1} presents a schematic of the hybrid photon magnon coupled system. The elliptical spiral ring resonator (ESRR) is nested inside an Elliptical Double Split Ring Resonator (EDSRR) with a Microstrip line (MSL) positioned under the lower edge of the EDSRR. A YIG sample is placed in the center of the MSL.

\begin{table}[t]
\caption{N-independent EDSRR and trace dimensions}
\label{tab:fixed}
\begin{ruledtabular}
\begin{tabular}{llr}
Symbol & Meaning & Value (mm)\\
\hline
$2a$ & outer ring, major & 20.7\\
$2b$ & outer ring, minor & 14.8\\
$2c$ & inner ring, major & 19.0\\
$2d$ & inner ring, minor & 12.7\\
$\tau$ & trace width & 0.3\\
$s$ & split gap & 0.2\\
$f$ & central opening & 1.4\\
\end{tabular}
\end{ruledtabular}
\end{table}

\begin{table}[t]
\caption{ESRR dimensions for varying $N$}
\label{tab:spiral}
\begin{ruledtabular}
\begin{tabular}{crr}
$N$ & $h_1$ (mm) & $h_2$ (mm)\\
\hline
1 & 2.1 & 3.0\\
3 & 4.2 & 6.5\\
5 & 6.3 & 10.0\\
7 & 8.4 & 13.5\\
9 & 10.5 & 17.1\\
\end{tabular}
\end{ruledtabular}
\end{table}

The two split rings couple to the MSL bringing microwave magnetic field towards the center of the ESRR\cite{baena2005}. The YIG film is placed on the center of the MSL so that it does not interfere with the varying geometrical parameters of the ESRR and stays at the same position for all the devices. We vary $N=1,3,5,7,9$ with all the other parameters fixed (Table \hyperref[tab:fixed]{I} and \hyperref[tab:spiral]{II}). The observed photon mode is the collective mode of ESRR+EDSRR+MSL. The simulations of the spiral resonator done without the EDSRR and EDSRR done without ESRR shows almost no resonance near 5.25 GHz, consistent with the result that shows a weak coupling of the spiral to feedline\cite{xiong2024}.

All the simulations were done using CST time domain solver, using the measured dimensions and the substrate parameters. To explore the behaviour of the system we simulate the transmission spectrum ($S_{21}$). Further, the simulated $|S_{21}(f,B)|$ locates the photon mode and the magnon mode anticrossing. The rf field component was extracted on the surface of the hybrid system ($h_\perp$), with the same power for every device at $f=$5.25GHz. These maps show the distribution of rf field for the elements of the resonators(\hyperref[fig:array]{Fig. 2(d)}) and which is the highest for $N=7$ among the considered systems.

The resonator are etched on a FR-4 substrate (thickness = $1$mm, with the relative permittivity $\epsilon_r=4.3$, loss tangent $\tan\delta=0.02$) having a copper ground plane of 35\,$\mu$m. The MSL has the dimensions of $24\,\mathrm{mm}\times1.9\,\mathrm{mm}\times35\,\mu\mathrm{m}$ with YIG on top ($3\,\mathrm{mm}\times3\,\mathrm{mm}\times25\,\mu\mathrm{m}$) of the MSL with the plane parallel to the substrate.

The devices were fabricated and the transmission $S_{21}(f,B)$ was recorded using a two port Vector Network Analyzer (VNA), while the electromagnet swept magnetic field in plane, perpendicular to the MSL axis from 50 to 202\,mT in the steps of 4\,mT. The crossing field is higher than the Kittel value \cite{kittel1948} by a factor that is the same across all five devices($\gamma_{eff}/2\pi$=18.9GHz/T). In the measurements made through the VNA, multiple reflections arrived at the output later and added external ripples to the $S_{21}$ parameter. We removed the cable delay ($-10.87$\,ns) and transformed each spectrum ($N=1-9$) with the Tukey gate of width of $\approx4$\,ns \cite{keysightTD}, further transforming it back to the original form. The gating process removed the echoes and kept only the resonator response.

\section{Theoretical Formalism}\label{sec:theory}

We describe the observed coupling in three steps. Firstly, the observed magnon mode and the collective photon mode is treated as two coupled oscillators, which gives the anticrossing and line-shape fit used to calculate $g$, $\kappa$, $\gamma_m$. Further the $g$ is written as the overlap of the radio-frequency field with the film, this accounts for the explanation of the variation of $g$ without the variation of the filling factor ($\eta$), and the last step describes the combined 5.25 GHz mode to be expanded as the sum of each individual mode of the conductors, with the spiral acting as the bridge which strengthen the coupling. At $5.25$\,GHz we observe the collective photon mode of the ESRR+EDSRR+MSL, which stays uniform across all the 5 samples and a YIG mode is observed following the Kittel equation\cite{kittel1948}.
\subsection{Quantum Model}
Using the rotating wave approximation\cite{huebl2013,zhang2014} we can describe the hybrid system(Fig. 1(b)) by the Hamiltonian:
\begin{equation}
\frac{\hat{H}}{\hbar}=\omega_c\hat{a}^\dagger\hat{a}+\omega_m\hat{m}^\dagger\hat{m}+g\left(\hat{a}^\dagger\hat{m}+\hat{m}^\dagger\hat{a}\right)
\label{eq:H}
\end{equation}

Here $\hat{a}^\dagger$ ($\hat{a}$), $\hat{m}^\dagger$ ($\hat{m}$) are the creation (annihilation) operators of the photon and magnon modes, $\omega_c$ and $\omega_m$ are their frequencies, $g$ is the coupling strength between them, $\kappa$ and $\gamma_m$ denote the photon and magnon loss rates, respectively. The corresponding complex frequencies are\cite{harder2018ssp}
\begin{equation}
\begin{split}
\omega_\pm={}&\frac{\omega_c+\omega_m}{2}-\frac{i(\kappa+\gamma_m)}{2}\\
&\!\!\pm\sqrt{g^2+\left(\frac{\omega_c-\omega_m-i(\kappa-\gamma_m)}{2}\right)^2}
\end{split}
\label{eq:wpm}
\end{equation}

At the crossing, $\omega_c=\omega_m$, the two branches are split by
\begin{equation}
\mathrm{Re}(\omega_+-\omega_-)=2\sqrt{g^2-\left(\frac{\kappa-\gamma_m}{2}\right)^2},
\label{eq:split}
\end{equation}

We find that the mode separation at the crossing differs from $2g$ by less than 2\% from the analytical value for the $N=7$ and $N=9$ ESRRs. For the $N=1$ resonator, however, the crossing separation underestimates the coupling strength. We therefore extract $g$ for $N=1$ to $N=9$ by fitting the full transmission lineshape \cite{harder2018ssp,gardiner1985}:
\begin{equation}
S_{21}(\omega)=1-\frac{\kappa_e}{i(\omega_c-\omega)+\kappa+\dfrac{g^2}{i(\omega_m-\omega)+\gamma_m}}
\label{eq:S21}
\end{equation}

Here, $\omega$ is the angular frequency of the microwave probe swept by the VNA, $\kappa_e$ is the external photon coupling rate. The uncertainty errors in g$_{meas}/2\pi$ were obtained by bootstrapped resampling of the fit (\hyperref[tab:results]{Table III}).

We identify the strong-coupling regime when $g>\kappa$ and $g>\gamma_m$. The cooperativity, $C=g^2/(\kappa\gamma_m)$, compares the coherent exchange rate with the two loss rates\cite{huebl2013,zhang2014}.
\subsection{Mode overlap model}
Using the mode-overlap model the photon-magnon coupling strength for planar resonator can be expressed as \cite{flower2019}
\begin{equation}
g = \frac{\gamma_e}{2}\sqrt{\frac{\mu_0 \hbar \omega_c \rho_s}{V_\mathrm{YIG}}}\,
\frac{\left| \int_{V_\mathrm{YIG}} \mathbf{h}_\perp \, \mathrm{d}V \right|}
{\sqrt{\int |\mathbf{H}|^2 \, \mathrm{d}V}},
\end{equation}
\label{eq:overlap}where $\gamma_e$ is the gyromagnetic ratio, $\rho_s$ is the spin density and $V_\mathrm{YIG}$ is the volume of the film, $\mathbf{H}$ is the magnetic field of the mode, and $\mathbf{h}_\perp$ is the ac-component of $\mathbf{H}$ perpendicular to the bias field, i.e. the only component which runs the precession of magnetization\cite{stancil2009}. The denominator plays the role of normalizing the field so that $g$ measures how much of a photon's field is visible to the YIG film.

The overlap integral in \hyperref[eq:overlap]{Eq.(5)} is linear in the mode field, i.e. for a superposition of modes, the overlap integral acts as a summation of the individual overlaps of the modes. At fixed mode normalization, the Cauchy--Schwarz inequality gives an upper bound with $g_\mathrm{max}\propto\sqrt{\eta}$, where $\eta$ is the fraction of the mode's magnetic-field energy within the YIG. This bound is reached when the field is uniform over the YIG volume and optimally aligned with the component that drives the magnetization. However $g_{meas}$ in our model does not scale according to the filling factor ($\eta\approx5-6\%$ for $N=1,3,7,9$ and $\eta = 2\%$ for $N$ =5) for all values of N hence we use the participation ratio as the subject of study \cite{tabuchi2014,weichselbaumer2019}.

\begin{figure*}[t]
\centering
\includegraphics[width=\textwidth]{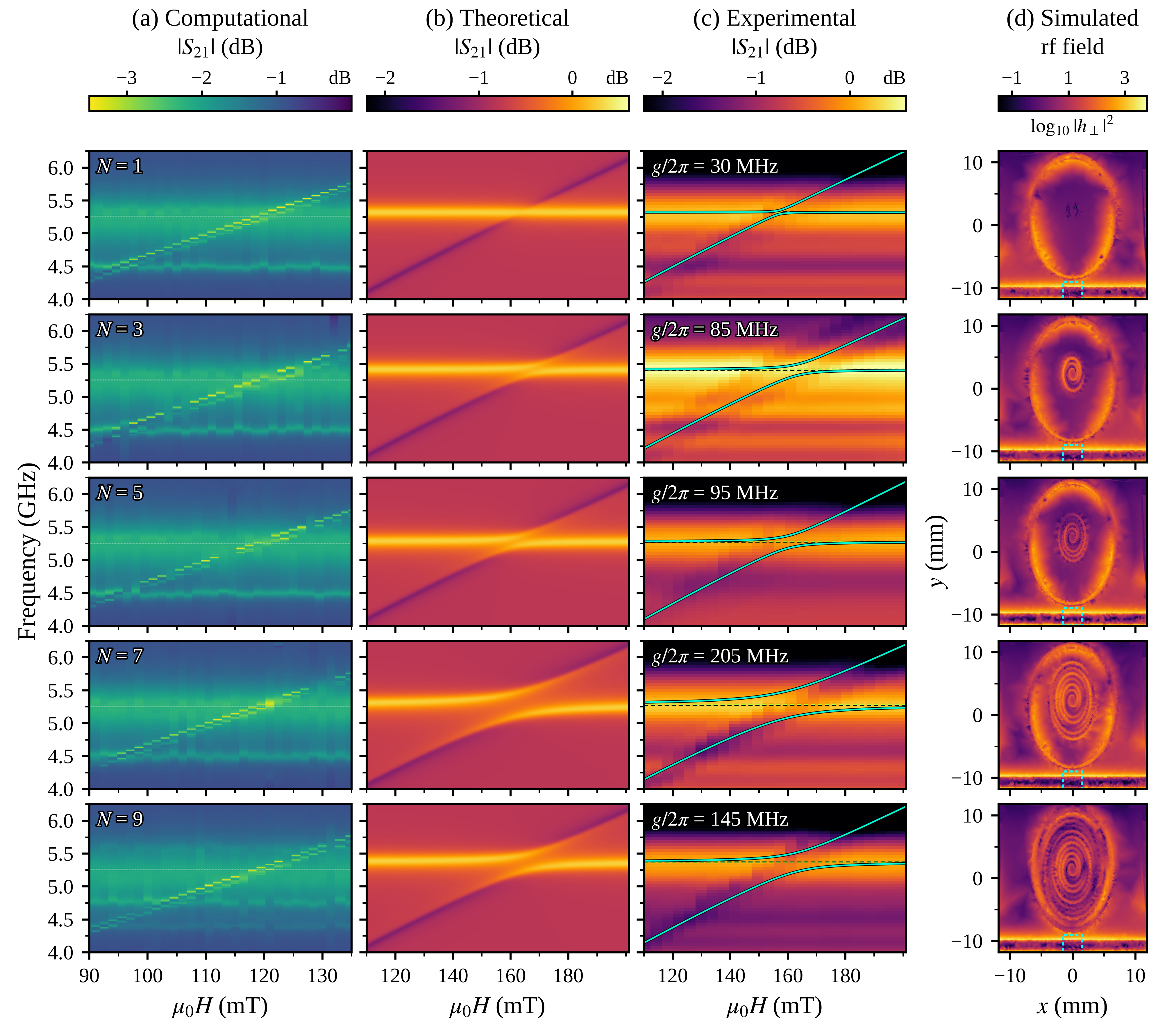}
\caption{Simulated, theoretical and measured response for $N=1$--9 (a) Simulated $|S_{21}|$ versus frequency and bias field used to detect the anticrossing (b) Theoretical $|S_{21}|$ calculated using \hyperref[eq:S21]{Eq. (4)} with $f_c$, $\kappa$, $\gamma_m$ from Table III (c) Experimental $|S_{21}|$ parameters with anticrossing fit and estimated coupling strengths ($g/2\pi$) (d) Simulated transverse rf magnetic field on the resonator plane at $f=$5.25GHz; the dashed square represents the position of the YIG film; x-y represents the in-plane coordinates of the surface of hybrid system.}
\label{fig:array}
\end{figure*}
The field is a superposition of the fields of the individual elements\cite{tominaga2025,minev2021},
\begin{equation}
\mathbf{H}=\sum_i c_i\mathbf{H}_i,\qquad p_i=|c_i|^2=\frac{U_i}{U_\mathrm{tot}},\qquad\sum_i p_i=1.
\label{eq:Hsum}
\end{equation}
here $i\in R_1, spiral, R_2$. Here $\mathbf{H}_i$ is normalized to store a unit worth of energy. Here $c_1$, $c_{sp}$ and $c_2$ are the weights of Ring mode configuration $R_1$(EDSRR+MSL) when both elements are in anti phase, of the spiral and $R_2$ when both elements are in phase respectively. The own coupling of the spiral ($g_{sp}$) is much smaller than the calculated values, hence we only consider the mode $R_2$\cite{xiong2024,usevicius2026}.

Configuration $R_2$, which is detuned from the 5.25~GHz mode by $\Delta_{12}$ ( where $\Delta_{12}$ is the difference in frequency of the two modes), to which the YIG film couples strongly ($g_2$). The spiral, detuned from the mode by $\Delta$, couples to both configuration with the strength of $J_1$ and $J_2$ hence acting as a bridge, which can be treated as a second order perturbation\cite{majer2007}, the 5.25GHz mode acquires a fraction of the spiral mode and through it, an admixture of $R_2$ as a whole mode. Since the overlap of $H_i$ in \hyperref[eq:overlap]{Eq. (5)} is linear the coherent sum can be given as
\begin{equation}
g=\sum_i c_ig_i=c_1g_1+c_{sp}g_{sp}+c_2g_2,
\label{eq:gsum}
\end{equation}
\begin{equation}
p_\mathrm{sp}\simeq\frac{J_1^2}{\Delta^2},\qquad c_2\simeq\frac{J_1J_2}{\Delta\Delta_{12}}.
\label{eq:psp-pert}
\end{equation}

Using \hyperref[eq:overlap]{Eq. (5)}, \hyperref[eq:gsum]{(7)} and \hyperref[eq:psp-pert]{(8)} we obtain
\begin{equation}
\begin{split}
g(N)\simeq{}&\frac{J_2}{J_1}\frac{\Delta}{\Delta_{12}}p_\mathrm{sp}(N)\frac{\gamma_e}{2}\sqrt{\frac{\mu_0\hbar\omega_c\rho_s}{V_\mathrm{YIG}}}\dfrac{\left|\int_{V_\mathrm{YIG}}\mathbf{h}_{\perp,2}\mathrm{d}V\right|}{\sqrt{\int|\mathbf{H_2}|^2\,\mathrm{d}V}}\\
&\equiv bp_\mathrm{sp}(N)
\end{split}
\label{eq:gb}
\end{equation}

The expansion in \hyperref[eq:gsum]{Eq. (7)} becomes $c_2g_2$ since $g_{sp}$ and $g_1$ i.e. the coupling strength of ESRR and $R_1$ mode is almost zero, $c_2g_2$ is the contribution of Ring mode $R_2$ scaled by its coupling constant ($g_2$), the constant $b$ is a scaling factor which remains the same for all five turns (b/2$\pi$= 875\,MHz) and $p_{sp}$ denotes the spiral participation ratio which changes as a function of $N$ (\hyperref[tab:results]{Table III}).
\begin{table*}[t]
\caption{Measured and calculated coupling strengths and cooperativities for each spiral turn number, $p_{sp}$ defines the spiral participation ratio from the rf field maps(\hyperref[fig:array]{Fig 2(d)}, \hyperref[eq:psp]{Eq. (10)}; $g_{calc}$ was calculated using \hyperref[eq:gb]{Eq(9)}, with $b/2\pi$=875~MHz; Magnon loss ($\gamma_m/2\pi=46.7$~MHz) and photon loss($\kappa/2\pi=100$~MHz)) for all five resonators.}
\label{tab:results}
\begin{ruledtabular}
\begin{tabular}{cccccc}
$N$ & $p_\mathrm{sp}$ & $g_\mathrm{meas}/2\pi$ (MHz) & $g_\mathrm{calc}/2\pi$ (MHz) & $C_\mathrm{meas}$ & $C_\mathrm{calc}$\\
\hline
1 & 0.067 & $30\pm29$ & 59 & 0.00--0.74 & 0.72\\
3 & 0.106 & $85\pm41$ & 93 & 0.43--3.35 & 1.84\\
5 & 0.072 & $95\pm34$ & 63 & 0.82--3.51 & 0.85\\
7 & 0.235 & $205\pm36$ & 206 & 6.19--12.33 & 9.1\\
9 & 0.158 & $145\pm35$ & 138 & 2.64--6.86 & 4.1\\
\end{tabular}
\end{ruledtabular}
\end{table*}

\section{Results and Discussion}\label{sec:results}

Figure 2 compares the simulated, theoretical, experimental transmission spectra and rf field across all five devices. The simulated $S_{21}$ shows anticrossing between the 5.25GHz photon mode with the magnon branch. The theoretical dispersive plots in Fig.2(b) were calculated using Eq.(4) and the parameters described in Table III, depicting the anticrossing trend with $g(N)$. Fig.2(c) shows the experimentally obtained colourplots, with the branches of Eq.(2) used to calculate $g(N)$.The field maps in Fig. 2(d) shows the participation of each component, the share of field carried by the spiral resonator, by contrast grows till $N=7$ and falls at $N=9$. This share is the participation ratio defined in Eq.(10).

\begin{figure*}[!t]
\centering
\includegraphics[width=\textwidth]{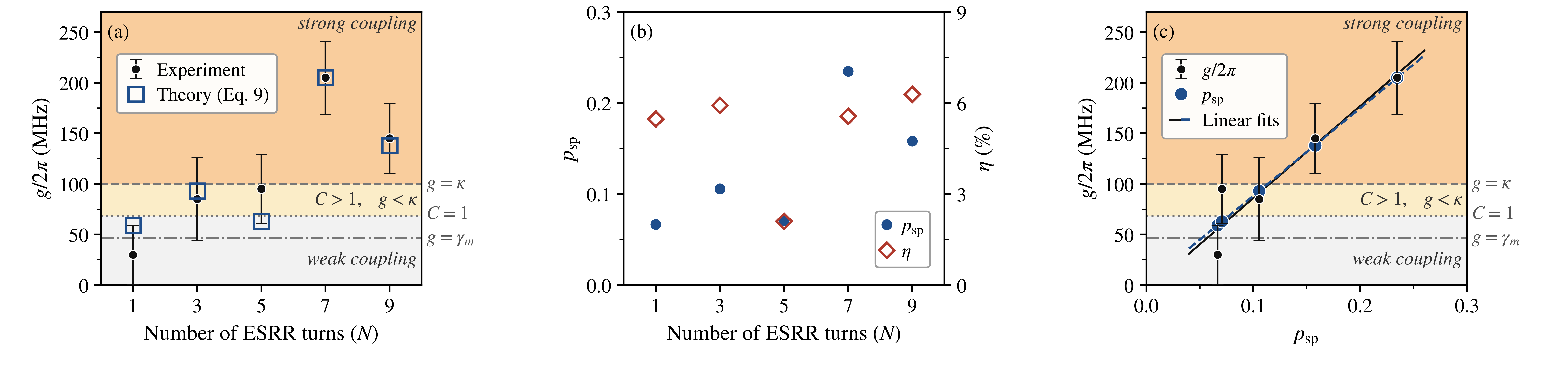}
\caption{ (a) Experimental and theoretical coupling strength versus the turn number of Elliptical Spiral ($N$) with the markers showing the error bars and horizontal guides indicating the coupling regimes the resonators lie in. (b) Variation of participation ratio ($p_{sp}$) and filling factor ($\eta$) with Number of turns ($N$) of the ESRR (c) Variation of coupling strength ($g/{2\pi}$) and participation ratio ($p_{sp}$) with a linear fit.}
\label{fig:gN}
\end{figure*}

We observed that in every device the magnon branch crossed the photon mode at $f=5.25$\,GHz with the value of magnetic field, $B=159\pm5$\,mT at which the two branches repelled and by fitting \hyperref[eq:S21]{equation (4)} to the full line-shape for each value of $N$ in the colorplots obtained. \hyperref[tab:results]{Table III} lists the fitted parameters. The coupling strength increases monotonically until $N=7$ to $g/2\pi=205$\,MHz and then falls to 145\,MHz for $N=9$, the photon and the magnon losses do not change with $N$, i.e. $\kappa/2\pi=100$\,MHz and $\gamma_m/2\pi=46.7$\,MHz, hence we get to know that $g>\kappa,\gamma_m$ and for both $N=7,9$ the device is strongly coupled\cite{bhoi2019prb,bhoi2017,girich2023,wagle2024,verma2024}; $N=3$ and 5 devices have $C>1$ but $g<\kappa$ and $N=1$ device is weakly coupled (\hyperref[fig:gN]{Fig. 3}). We further find that increasing the number of turns at fixed outer dimensions shifts the resonator towards strong coupling regime, but the coupling strength did not monotonically increase, i.e. it increased until N=7 and further dropped down for N=9 but still stood in the same strong coupling regime.

Fig.3(a) summarises the trend for all the five devices. The measured coupling strength (circles) shows that $N$=1 lies in the weak coupling regime with negligible coupling and the strength rises until $N$=7 and decreases for $N$=9. The coupling regimes are divided with respect to Cooperativity(C), $\kappa/2\pi$ and $\gamma_m/2\pi$, where the weak coupling is defined by $g<\kappa,\gamma_m(C<1)$, the middle (coupling induced transparency) range is defined by $g<\kappa$ and the strong coupling is defined by $g>\kappa,\gamma_m(C>1)$. The squares denote the theoretical values obtained using Eq.(9), i.e $g=bp_{sp}$, with a single constant $b/2\pi$=875 MHz and $p_{sp}$ obtained using Eq.(10).
A larger field at the film is usually the reason for a larger $g$\cite{mckenzie2019,golovchanskiy2021,ghirri2023}. However in our study the simulated transverse field over the film at equal parametric runs, change by less than 10\% for $N=1$ to 9, which does not account for the variation in g. This suggests that the field is dominated by the MSL\cite{rao2020} along with the EDSRR but what varies with N of the ESRR is how well the collective mode is shared among the conductors, which is quantified by the participation ratio, given by
\begin{equation}
p_\mathrm{sp}=\frac{\sum_{\Omega_\mathrm{sp}}|\mathbf{h}_\perp|^2\,\Delta A}{\sum_{\Omega_\mathrm{res}}|\mathbf{h}_\perp|^2\,\Delta A},
\label{eq:psp}
\end{equation}
where $\Omega_\mathrm{sp}$ represents the spiral region, $\Omega_\mathrm{res}$ represents the resonator plane without the MSL, and $\Delta A$ is the area per sampling point; it is a 2D estimate of \hyperref[eq:Hsum]{Eq. (6)}. The participation rises overall from $0.067$ at $N=1$ to a peak share ratio at $N=7$ of $0.235$ and then falls for $N=9$ to $0.158$ (\hyperref[fig:array]{Fig. 2(d), 3}). We find a good linear dependence of the coupling strength on participation ratio (Fig. 3(c)).
Equation (9) with a single constant describes all five devices, where $b/2\pi$ = 875 MHz, $\chi^2$ = 1.93 (4 d.o.f), with the coupling constants given in \hyperref[tab:results]{Table III} .

\section{Conclusion}\label{sec:conclusion}
We show that the coupling strength of a hybrid system consisting of planar multi-element resonator is set by the variation of the mode participation in the conductors and not only by the magnetic filling factor. In our model we tune the coupling strength ($g/2\pi$) by varying the turn number of the ESRR from $N=1$ ($g/2\pi$= 30MHz) to $N=9$ ($g/2\pi$= 145MHz), with strength peaking at $N=7$ ($g/2\pi$= 205MHz), while the other parameters are kept constant. We describe the behaviour using a coupled model where the spiral whose own field barely reaches the film, participates in the coupling by bringing the currents in the two ring modes in phase, which tend to cancel each other without the spiral resonator, and further the strength increases with the participation ratio. The participation ratio can be treated as a future design parameter for the coupling of magnon qubit interfaces in superconducting spiral circuits.
\section{Acknowledgement}
This work was supported by Science and Engineering Research Board (SERB), India (Grant No. SRG/2023/001355), and the Anusandhan National Research Foundation (ANRF), India (Sanction Nos. ANRF/IRG/2025/001896/PS and ANRF/ARG/2025/006596/PS). Additional support was received from the Council of Science \& Technology, Uttar Pradesh (CSTUP) under Project IDs 2470 (Sanction No. CST/D-1520) and 4482 (Sanction No. CST/D-7/8).
\clearpage
\onecolumngrid
\section*{References}
\twocolumngrid

\end{document}